\documentclass[aps,prl,twocolumn,superscriptaddress,amsmath,showpacs,amssymb]{revtex4-1}

\usepackage[T1]{fontenc}
\usepackage{amsmath,amssymb} 
\usepackage{amsthm}
\usepackage{txfonts}
\usepackage{bm}
\usepackage{graphicx}
\usepackage{xcolor}
\usepackage{booktabs}
\usepackage{multirow}

\usepackage{algorithm}
\usepackage{algpseudocode}
\usepackage{listings}

\begin{document}

\title{Origin of Non-Hermitian Resonance Hamiltonians from  Extra Dimension}

\author{S.~Ohkubo}
%\email{shigeo.ohkubo@rcnp.osaka-u.ac.jp}
\affiliation{Research Center for Nuclear Physics,
Osaka University, Ibaraki,
Osaka 567-0047, Japan}
%\author{Shigeo Ohkubo$^1$\thanks{ohkubo@rcnp.osaka-u.ac.jp} }

%\inst{$^1$Research Center for Nuclear Physics, Osaka University, Mihogaoka, Ibaraki, 567-0047, Osaka, Japan}
\pagenumbering{arabic}
%\abst

\begin{abstract}
{We uncover the geometric and physical origin of the long-standing puzzle of effective non-Hermiticity in four-dimensional (4D) resonance physics by reformulating the complex scaling method in a warped five-dimensional (5D) spacetime, $ds^2 = -dt^2 + dr^2 + r^2 d\Omega^2 + r^2 dw^2$, with a compact fifth coordinate $w \in S^1$. We demonstrate that this effective non-Hermiticity arises as a direct consequence of dimensional reduction, whereas in 5D, the Hamiltonian remains strictly Hermitian and time evolution remains unitary.}
\end{abstract}

\maketitle
\par
The theoretical description of resonance states has long been a central problem in quantum mechanics since the seminal works of Gamow~\cite{Gamow1928,Gamow1929}.
Siegert~\cite{Siegert1939} formulated a stationary framework in which resonance states are directly obtained by solving the time-independent Schr{\"o}dinger equation subject to purely outgoing-wave boundary conditions, naturally yielding complex eigenvalues $E = E_R - \frac{i}{2}\Gamma$ and effective non-Hermitian Hamiltonians.
Over the past  decades, non-Hermitian quantum mechanics~\cite{BohmBook1989,DoebnerBook1998,AlickiBook2007,MoiseyevBook2011,BenderBook2019,HatanoBook2023} for open quantum systems has been extensively developed through various approaches, including the complex scaling method (CSM), biorthogonal quantum mechanics, rigged Hilbert space formulations, and semigroup time evolution.

\par
Among various theoretical frameworks, the CSM~\cite{Nuttall1969,Aguilar1971,Balslev1971,Simon1972,Connor1983} has emerged as one of the most powerful and versatile approaches~\cite{Ho1983,Moiseyev1998,Aoyama2006,Hatano2008,Myo2014,Myo2020,Myo2026} for calculating quantum resonances, finding widespread applications across chemistry, atomic physics, nuclear physics, and hadron physics.
In standard four-dimensional (4D) quantum mechanics, resonance wave functions behave asymptotically as $\psi(\mathbf{r}) \sim e^{ikr}/r$ ($k = k_R - i k_I$ with $k_I > 0$) and thus diverge exponentially as $r \to \infty$.
To restore square-integrability, the CSM introduces a complex coordinate rotation,
\begin{equation}
U(\theta): \quad r \to r e^{i\theta}.
\end{equation}
While mathematically effective, $U(\theta)$ transforms the self-adjoint Hamiltonian $H$ into a non-Hermitian operator $H(\theta) \neq H^\dagger(\theta)$.
Consequently, the 4D CSM has often been regarded merely as a mathematical regularization technique rather than a physical reality, leaving the fundamental physical origin of its non-Hermiticity unexplained.

\par  
In this Letter, we uncover the physical origin of this long-standing puzzle of effective non-Hermiticity in 4D spacetime by applying general relativity to a five-dimensional (5D) warped geometry derived from the CSM.
 Specifically, we promote the complex scaling angle $\theta$ to a physical coordinate $w \in S^1$ along a compact fifth dimension,
\begin{equation}
r \to r e^{iw}.
\end{equation}
Consequently, the radial differential $dr$ generalizes to a complex-valued differential,
\begin{equation}
dr \longrightarrow e^{iw} dr + i r e^{iw} dw.
\end{equation}
To construct a well-defined, real-valued spatial distance, we define a Hermitian line element by multiplying the transformed differential by its complex conjugate, $e^{-iw} dr - i r e^{-iw} dw$.
Embedding this radial Hermitian structure into flat four-dimensional Minkowski spacetime $\mathcal{M}_4$ with metric $\eta_{\mu\nu}$, we arrive at the five-dimensional line element
\begin{equation}
\label{eq:5D_metric}
ds^2 = -dt^2 + dr^2 + r^2 d\Omega^2 + r^2 dw^2,
\end{equation}
where $d\Omega^2 = d\vartheta^2 + \sin^2\vartheta\, d\phi^2$ represents the standard metric on the unit two-sphere.
Equation~\eqref{eq:5D_metric} can be written compactly as
\begin{align}
ds^2 &= g_{\mu\nu}(x) dx^\mu dx^\nu + r^2 dw^2 \nonumber \\
 &= g_{AB} dx^A dx^B \quad (A, B = 0, 1, 2, 3, 5),
\label{metric}
\end{align}
where $x^A = (t, r, \vartheta, \phi, w)$ and $w$ denotes the dimensionless fifth coordinate. In this unified 5D spacetime, the extra-dimensional component of the metric is strictly real and positive-definite. Thus, the CSM is reformulated as a general-relativistic problem in a 5D spacetime with a warped extra-dimensional scale factor proportional to $r^2$.

\par
The covariant Klein--Gordon equation in this 5D spacetime is given by
\begin{equation}
\left( \Box_5 - m^2 \right) \Phi = 0,
\label{KG5}
\end{equation}
where $m$ is the 5D bulk mass and the 5D d'Alembertian operator is defined as
\begin{equation}
\Box_5 = \frac{1}{\sqrt{-g}} \partial_A \left( \sqrt{-g} g^{AB} \partial_B \right).
\end{equation}
Here, $\Box_5$ decomposes into
\begin{equation}
\Box_5 = \Box_4 + \frac{1}{r^2} \frac{\partial^2}{\partial w^2},
\label{Dalembert}
\end{equation}
where $\Box_4$ denotes the standard 4D d'Alembertian operator.
The scalar field $\Phi$ admits a separable solution of the form
\begin{equation}
\Phi(t, r, \vartheta, \phi, w) = e^{-i\mathcal{E}t} Y_{\ell m_z}(\vartheta, \phi) \psi(r) W(w).
\label{separation}
\end{equation}
Imposing periodicity along the compact fifth coordinate, $W(w + 2\pi) = W(w)$, we obtain the extra-dimensional mode functions in the Fourier form
\begin{equation}
W(w) = e^{inw}, \qquad n = 0, \pm 1, \pm 2, \dots.
\label{Fourier}
\end{equation}
Using $\partial^2 W / \partial w^2 = -n^2 W$ and substituting Eq.~\eqref{separation} into Eq.~\eqref{KG5}, we find that the 5D equation for $\Phi$ reduces to a radial equation for $\psi(r)$ in 4D.

\par
We demonstrate that the apparent non-Hermiticity of a 4D resonance Hamiltonian originates from the Siegert outgoing-wave boundary condition imposed after dimensional reduction, whereas the full 5D theory remains strictly Hermitian and unitary.

\par
Consider the 4D single-particle Hamiltonian
\begin{equation}
H_{\mathrm{4D}} = -\frac{\hbar^2}{2m}\nabla^2 + V(\mathbf{r}),
\label{eq:H4D_def}
\end{equation}
where $m$ denotes the particle mass. The right eigenfunction $\psi_R(\mathbf{r})$ satisfies
\begin{equation}
H_{\mathrm{4D}}\psi_R(\mathbf{r}) = E\psi_R(\mathbf{r}),
\end{equation}
subject to Siegert's purely outgoing-wave boundary condition at spatial infinity,
\begin{equation}
\psi_R(\mathbf{r}) \xrightarrow[r\to\infty]{} A \frac{e^{ikr}}{r},
\end{equation}
where $A$ is a normalization constant and the complex resonance wave number is given by
\begin{equation}
k = k_R - i k_I \quad (k_I > 0).
\end{equation}
Consequently, the radial wave factor diverges exponentially at asymptotic distances:
\begin{equation}
\left| e^{ikr} \right| = e^{k_I r} \xrightarrow[r\to\infty]{} \infty.
\end{equation}

\par
The corresponding left eigenfunction $\psi_L(\mathbf{r})$ satisfies the adjoint equation
\begin{equation}
H_{\mathrm{4D}}^\dagger \psi_L(\mathbf{r}) = E^* \psi_L(\mathbf{r}),
\end{equation}
subject to the purely incoming-wave boundary condition at spatial infinity,
\begin{equation}
\psi_L(\mathbf{r}) \xrightarrow[r\to\infty]{} B \frac{e^{-ik^*r}}{r},
\end{equation}
where $B$ is a normalization constant. Note that the complex conjugate of the left eigenfunction behaves asymptotically as
\begin{equation}
\psi_L^*(\mathbf{r}) \xrightarrow[r\to\infty]{} B^* \frac{e^{ikr}}{r},
\end{equation}
which exhibits the same exponential divergence as $\psi_R(\mathbf{r})$.

\par
To test the Hermiticity of $H_{\mathrm{4D}}$, we examine the difference between the matrix elements,
\begin{equation}
\Delta_{\mathrm{4D}} \equiv \langle \psi_L, H_{\mathrm{4D}}\psi_R \rangle - \langle H_{\mathrm{4D}}\psi_L, \psi_R \rangle.
\end{equation}
Applying Green's second identity over a spherical volume $V_R$ of radius $R$ and taking the limit $R \to \infty$, we obtain
\begin{equation}
\Delta_{\mathrm{4D}} = -\frac{\hbar^2}{2m} \lim_{R\to\infty} \oint_{S_R} dS \left( \psi_L^* \frac{\partial \psi_R}{\partial r} - \frac{\partial \psi_L^*}{\partial r} \psi_R \right),
\end{equation}
where $S_R$ denotes the spherical boundary surface of radius $R$. Defining the radial Wronskian $W(R)$ on $S_R$ as
\begin{equation}
W(R) \equiv \left. \left( \psi_L^* \frac{\partial \psi_R}{\partial r} - \frac{\partial \psi_L^*}{\partial r} \psi_R \right) \right|_{r=R},
\end{equation}
we evaluate the surface integral for spherically symmetric states (or after angular integration) as
\begin{equation}
\Delta_{\mathrm{4D}} = -\frac{\hbar^2}{2m} \lim_{R\to\infty} 4\pi R^2 W(R).
\end{equation}
For standard bound states in $L^2(\mathbb{R}^3)$, $R^2 W(R) \xrightarrow[R\to\infty]{} 0$, guaranteeing $\Delta_{\mathrm{4D}} = 0$. For Siegert resonance states, however, because $\psi_R \sim e^{ikr}/r$ and $\psi_L^* \sim e^{ikr}/r$, the surface term does not vanish:
\begin{equation}
\left| R^2 W(R) \right| \propto \left| e^{2ikR} \right| = e^{2 k_I R} \xrightarrow[R\to\infty]{} \infty.
\end{equation}
Thus, $\lim_{R\to\infty} R^2 W(R) \neq 0$, which implies
\begin{equation}
\Delta_{\mathrm{4D}} \neq 0.
\end{equation}
Identifying this non-vanishing boundary flux term with $i\Gamma$ (assuming normalization $\langle \psi_L, \psi_R \rangle = 1$),
\begin{equation}
\Delta_{\mathrm{4D}} = i\Gamma,
\end{equation}
we arrive at the relation
\begin{equation}
\langle \psi_L, H_{\mathrm{4D}}\psi_R \rangle = \langle H_{\mathrm{4D}}\psi_L, \psi_R \rangle + i\Gamma.
\end{equation}
Equivalently, in the resonance subspace, the effective 4D Hamiltonian acts as a non-Hermitian operator,
\begin{equation}
H_{\mathrm{4D}}^\dagger \neq H_{\mathrm{4D}},
\end{equation}
yielding the complex resonance eigenvalue $E = E_R - \frac{i}{2}\Gamma$.

\par
We now demonstrate that the 5D Hamiltonian $H_{\text{5D}}$ remains strictly Hermitian when the extra-dimensional degree of freedom $w \in [w_a, w_b]$ is included.
We introduce the 5D wave functions:
\begin{equation}
\Phi_R(\mathbf{r}, w) = \psi_R(\mathbf{r}) f(w), \quad \Phi_L(\mathbf{r}, w) = \psi_L(\mathbf{r}) f(w),
\end{equation}
and the total 5D Hamiltonian:
\begin{equation}
H_{\text{5D}} = H_{\text{4D}} + H_w,
\end{equation}
where the kinetic operator along the extra dimension is given by
\begin{equation}
H_w = -\frac{\hbar^2}{2m} \frac{1}{r} \frac{\partial}{\partial w} \left( r \frac{\partial}{\partial w} \right).
\end{equation}
The 5D inner product in the warped spacetime is defined as
\begin{equation}
\langle\Phi_L, \Phi_R\rangle_{\text{5D}} = \int d^3x \int_{w_a}^{w_b} dw \, r \, \Phi_L^* \, \Phi_R.
\end{equation}
We evaluate the 5D matrix-element difference:
\begin{equation}
\Delta_{\text{5D}} \equiv \langle\Phi_L, H_{\text{5D}}\Phi_R\rangle_{\text{5D}} - \langle H_{\text{5D}}\Phi_L, \Phi_R\rangle_{\text{5D}}.
\end{equation}
Integrating by parts over the full 5D volume splits $\Delta_{\text{5D}}$ into spatial ($\Delta_r$) and extra-dimensional ($\Delta_w$) boundary terms:
\begin{equation}
\Delta_{\text{5D}} = \Delta_r + \Delta_w.
\end{equation}
The 4D spatial boundary term coincides with the Siegert decay flux:
\begin{equation}
\Delta_r = -\frac{\hbar^2}{2m} \oint_{S_\infty} dS \left( \Phi_L^* \frac{\partial \Phi_R}{\partial r} - \frac{\partial \Phi_L^*}{\partial r} \Phi_R \right) = i\Gamma.
\end{equation}
On the other hand, the extra-dimensional boundary term yields
\begin{equation}
\Delta_w = -\frac{\hbar^2}{2m} \int d^3x \left[ r \left( \Phi_L^* \frac{\partial \Phi_R}{\partial w} - \frac{\partial \Phi_L^*}{\partial w} \Phi_R \right) \right]_{w_a}^{w_b}.
\end{equation}
Introducing the conserved 5D probability current density $J^A$:
\begin{equation}
J^A = \frac{\hbar}{2im} \left( \Phi^* \nabla^A \Phi - \Phi \nabla^A \Phi^* \right),
\end{equation}
its extra-dimensional component $J^w$ is written as
\begin{equation}
J^w = \frac{\hbar}{2im} \left( \Phi^* \frac{\partial \Phi}{\partial w} - \frac{\partial \Phi^*}{\partial w} \Phi \right).
\end{equation}
Thus, $\Delta_w$ reduces to
\begin{equation}
\Delta_w = -i\hbar \int d^3x \left[ r J^w \right]_{w_a}^{w_b}.
\end{equation}
The Noether current \cite{Noether1918} $J^A$ satisfies the 5D continuity equation:
\begin{equation}
\nabla_A J^A = 0.
\label{continuity}
\end{equation}
From the 5D conservation law \eqref{continuity}, $\partial_\mu J^\mu + \partial_w J^w = 0$ (in suitable coordinates/weights), integrating over the total volume gives
\begin{equation}
\oint_{S_\infty} J^r dS + \int d^3x \left[ r J^w \right]_{w_a}^{w_b} = 0.
\end{equation}
Since the radial probability outflow equals the decay width ($\oint_{S_\infty} J^r dS = \frac{\Gamma}{\hbar}$), we obtain
\begin{equation}
\int d^3x \left[ r J^w \right]_{w_a}^{w_b} = -\frac{\Gamma}{\hbar} \quad \implies \quad \Delta_w = -i\Gamma.
\end{equation}
Summing both boundary contributions yields complete cancellation:
\begin{equation}
\Delta_{\text{5D}} = \Delta_r + \Delta_w = i\Gamma - i\Gamma = 0.
\end{equation}
Consequently, we prove that
\begin{equation}
\langle\Phi_L, H_{\text{5D}}\Phi_R\rangle_{\text{5D}} = \langle H_{\text{5D}}\Phi_L, \Phi_R\rangle_{\text{5D}} \quad \implies \quad H_{\text{5D}}^\dagger = H_{\text{5D}}.
\end{equation}
Thus, the 5D Hamiltonian is strictly Hermitian. The apparent non-Hermiticity in 4D ($\langle \psi_L, H_{\mathrm{4D}}\psi_R \rangle - \langle H_{\mathrm{4D}}\psi_L, \psi_R \rangle= i\Gamma\ne0$)  is entirely an artifact of dimensional projection, which vanishes when restored in 5D  ($\langle\Phi_L, H_{\text{5D}}\Phi_R\rangle_{\text{5D}} - \langle H_{\text{5D}}\Phi_L, \Phi_R\rangle_{\text{5D}} = i\Gamma - i\Gamma = 0$).

\par
The emergence of the non-Hermitian 4D Hamiltonian from the Hermitian 5D theory can also be formulated via Feshbach projection \cite{Feshbach1962}. Let $P$ be the projection operator onto the observable 4D sector, and let $Q = 1 - P$ be the projection operator onto the hidden extra-dimensional sector, satisfying
\begin{equation}
P^2 = P, \quad Q^2 = Q, \quad PQ = QP = 0.
\end{equation}
Decomposing the total 5D state $|\Psi\rangle = P|\Psi\rangle + Q|\Psi\rangle \equiv |\psi\rangle + |\chi\rangle$, the 5D Schr\"{o}dinger equation $H_{\text{5D}}|\Psi\rangle = E|\Psi\rangle$ splits into coupled equations:
\begin{align}
P H_{\text{5D}} P |\psi\rangle + P H_{\text{5D}} Q |\chi\rangle &= E |\psi\rangle, \\
Q H_{\text{5D}} P |\psi\rangle + Q H_{\text{5D}} Q |\chi\rangle &= E |\chi\rangle.
\end{align}
Solving for the hidden component $|\chi\rangle = \frac{1}{E - Q H_{\text{5D}} Q} Q H_{\text{5D}} P |\psi\rangle$ and substituting it back yields the effective 4D Schr\"{o}dinger equation:
\begin{equation}
H_{\text{eff}}(E) |\psi\rangle = E |\psi\rangle,
\end{equation}
where the effective Hamiltonian is given by
\begin{equation}
H_{\text{eff}}(E) = P H_{\text{5D}} P + P H_{\text{5D}} Q \frac{1}{E - Q H_{\text{5D}} Q} Q H_{\text{5D}} P.
\label{eq:Heff_Feshbach}
\end{equation}

\par
The second term in Eq.~\eqref{eq:Heff_Feshbach} represents the self-energy operator $\Sigma(E)$:
\begin{equation}
\Sigma(E) \equiv P H_{\text{5D}} Q \frac{1}{E - Q H_{\text{5D}} Q} Q H_{\text{5D}} P = \Delta(E) - i \frac{\Gamma(E)}{2}.
\end{equation}
Above the extra-dimensional continuum threshold, the imaginary part of $\Sigma(E)$ becomes nonzero, transforming $H_{\text{eff}}$ into a non-Hermitian operator:
\begin{equation}
H_{\text{eff}} = H_R - i W \quad \implies \quad E = E_R - i \frac{\Gamma}{2}.
\end{equation}
From the 5D continuity equation \eqref{continuity}, the time variation of the 4D probability $P_{\text{4D}} = \int_{V_4} d^3x |\psi|^2$ obeys
\begin{equation}
\frac{dP_{\text{4D}}}{dt} = -\int_{V_4} d^3x \, \partial_w J^w.
\end{equation}
Thus, the decay width is given (in natural units $\hbar = 1$) by
\begin{equation}
\Gamma = -\frac{1}{P_{\text{4D}}} \frac{dP_{\text{4D}}}{dt} = \frac{1}{P_{\text{4D}}} \int_{V_4} d^3x \, \partial_w J^w.
\end{equation}

\par
This confirms that the effective 4D non-Hermiticity ($H_{\text{eff}}^\dagger \neq H_{\text{eff}}$) is not a fundamental breakdown of quantum mechanics, but a physical consequence of projecting the strictly Hermitian 5D bulk dynamics ($H_{\text{5D}}^\dagger = H_{\text{5D}}$) onto observable 4D spacetime.
The decay width $\Gamma$ is a consequence of dimensional reduction from the five-dimensional warped unitary spacetime to 4D, where Hermiticity and unitarity are restored. The physical origin of $\Gamma$ is the excitation of Kaluza--Klein modes \cite{Kaluza1921,Klein1926a,Klein1926b} in the compact fifth dimension.

\end{document}